\documentclass[%
preprintnumbers,
nofootinbib,
 amsmath,amssymb,
 aps,
 showkeys,
]{revtex4-2}

\usepackage{graphicx}
\usepackage{dcolumn}
\usepackage{bm, color}
\usepackage{here}

\begin{document}

\title{More on the cancellation controversy in the time-dependent Aharonov-Bohm effect}


\author{Masashi Wakamatsu}
\email{wakamatu@post.kek.jp}

\affiliation{%
KEK Theory Center, Institute of Particle and Nuclear Studies,
High Energy Accelerator Research Organization (KEK),
Oho 1-1, Tsukuba, 305-0801, Ibaraki, Japan
}%

\date{\today}


\begin{abstract}
Whether the time-dependent Aharonov-Bohm (AB) effect ever exists or not 
has been a subject of long-standing debate. 
What makes the problem difficult is the complicated function of the 
induced electric field generated by the time-dependent magnetic field.
Based on the 4-dimensional Stokes theorem, Singleton et al. claim that
the effect of the induced electric field precisely cancels
the time-dependent part of the AB phase shift.
On the other hand, it is now recognized that there is another contribution 
to the time-dependent AB phase shift, which is called the kinetic phase shift.
Theoretically, it is given by the difference between the changes in the electron 
kinetic energies along the right and left paths surrounding the solenoid.
Interestingly, it was shown by Gao that the account of this term leads to
a similar cancellation of the time-dependent part of the AB phase shift,
which resembles Singleton et al.'s prediction. 
It seems to us that, if both claims were correct, there is a risk of double 
counting the effect of the induced electric field. 
The purpose of the present paper is to prove that this suspicion is correct.
We also reveal another remarkable function of the induced electric field.
\end{abstract}




\keywords{time-dependent Aharonov-Bohm effect, role of induced electric field,
4-dimensional Stokes theorem, cancellation controversy}


\pacs{03.65.Ta, 03.65.-w, 01.55.+b, 03.65.Vf}

\maketitle


\section{Introduction}
\label{section1}

Now, there is no doubt about the existence of the Aharonov-Bohm effect
(AB effect) \cite{AB1959}-\nocite{Tonomura1986}\cite{Osakabe1986}, also called 
the Ehrenberg-Siday-Aharonov-Bohm effect \cite{ES1949}, although
various opinions still remain concerning its theoretical interpretation.
(There are several reviews of the AB effect. See, for instance, \cite{Peshkin1981}
\nocite{OP1985}\nocite{PT1989}-\cite{WKZZ2018}.)
As a natural extension, a possible existence of the time-dependent AB effect 
was also pointed out quite a while ago \cite{PT1989},\cite{LYGC1992}\nocite{ADC2000}
\nocite{GNS2011}\nocite{JZWLD2017}-\cite{CM2019}. 
Unfortunately, no experimental signal showing its existence has ever been observed. 
Even worse, there is no firm consensus on its existence or non-existence
backed by rigorous theoretical grounds.
Probably, one of the most impressive theoretical works on this difficult 
problem are those by Singleton and Vagenas \cite{SV2013}.
Their argument is based on the 4-dimensional Stokes theorem, which dictates
that the time-dependent AB phase shift is given by either of the two
different theoretical expressions, i.e., as the closed-loop line integral of the 4-vector
potential or as the 2-dimensional area integral of the electromagnetic
field strength tensor. 
Based on the area integral side of the electromagnetic field strength tensor, 
Singleton and Vagenas claim that the effect of the induced electric field precisely 
cancels the the time-dependent part of the AB phase shift.
In this analysis, however, they did not pay enough attention to 
the question of whether they obtain the same prediction from both sides of 
the 4-dimensional Stokes theorem.
A little later, Macdougall and Singleton noticed that such a cancellation
does not occur, if the closed-loop integral side of the 4-dimensional
Stokes theorem is used, at least in the widely-used $A^0 = 0$ gauge \cite{MS2014}.
This could be expected, because, as long as one is working in the $A^0 = 0$ 
gauge, no trace of the induced electric field is contained in the closed-loop 
integral of the 4-vector potential. 
Then, to take account of the effect of the induced electric field, they proposed 
to move from the $A^0 = 0$ gauge to another gauge generated by the gauge 
transformation given by $A_\mu \rightarrow A_\mu + \partial_\mu \chi$ 
with the multi-valued gauge function $\chi (x) = - \,K \,R^2 \,B (t) \,\phi / 2$.
Here, $B (t)$ denotes the uniform but time-dependent magnetic field inside
an infinitely-long solenoid with radius $R$, while $\phi$ represents the
azimuthal angle in the cylindrical coordinate $\bm{x} = (\rho, \phi, z)$.  
The parameter $K$ is supposed to be an arbitrary constant 
within the range $0 \leq K \leq 1$. 
They argue that the prediction of the AB phase shift based on the
closed-line integral coincides with the prediction obtained from the area 
integral of the electromagnetic field only when the parameter $K$ is chosen to
be $1/2$. This observation further led them to conclude that the expression of the 
closed-loop integral of the 4-vector potential is , in general, gauge non-invariant, 
and that the 4-dimensional Stokes theorem is likely to break down in the setting of the 
time-dependent AB effect. It seems to us that this is an unacceptable conclusion.  

\vspace{1mm}
On the other hand, it has been gradually recognized that the AB phase shift in
the setting of the time-varying magnetic flux is not given solely by
a closed space-time integral of the vector potential. 
There is an additional contribution called the kinetic phase shift to the net 
AB phase shift. The latter phase of shift is given by the difference between the 
changes in the electron kinetic energies along the right and left paths $C_1$ and $C_2$ 
surrounding the solenoid. In particular, assuming semi-circle paths for 
both of $C_1$ and $C_2$, Gao showed that this kinetic phase shift can be
analytically evaluated \cite{Gao2025}. 
Surprisingly, it turned out that by adding this kinetic phase shift term to the 
familiar AB phase shift part, a very similar cancellation as claimed by Singleton 
et al. occurs, thereby being led to the conclusion that the total AB phase shift
reduces to a time-independent constant. This is a very mysterious coincidence, 
because what is evaluated by Singleton et al. and Gao are totally different pieces
in the theoretical framework of the time-dependent AB phase shift. 
The purpose of the present paper is to calm this confusing situation,
especially by paying careful attention to the complicated function of the induced
electric field in the setting of the time-dependent magnetic flux.

\vspace{2mm}
The paper is organized as follows. 
First in sect.\ref{section2}, we briefly review the argument by Macdougall and
Singleton \cite{MS2014}. In the argument by using a multi-valued gauge 
transformation, they concluded that the closed-loop integral of the 4-vector
potential is not necessarily a gauge-invariant quantity, and that the 4-dimensional 
Stokes theorem is in general broken. 
We shall develop a counterargument to their claim in
sect.\ref{section3}. Next, in sect.\ref{section4}, after briefly introducing Gao's argument
on the contribution of the kinetic phase shift to the net AB phase shift,
we try to clarify the reason why Gao's analysis and Singleton et al.' analysis lead
to a similar cancellation of the time-dependent part of the AB phase 
shift \cite{Gao2025},\cite{MS2014}.
Nevertheless, we also show that there is a critical difference in what the two 
analyses insist.
In sect.\ref{section5}, we point out another interesting phenomenon generated by
the induced electric field, i.e.,the oscillation of the interference peak of
the electron beams due to the action of the Lorentz force generated by the induced 
electric field. Finally in sect.\ref{section6}, after summarizing what is clarified
by the present study, some proposals are made to settle the question of the existence
or non-existence of the time-dependent AB effect.

\section{\label{sec2}Macdougall and Singleton's argument about
the 4-dimensional Stokes theorem in the time-dependent Aharonov-Bohm effect}
\label{section2}

First, we introduce the outline of Macdougall and Singleton's cancellation argument 
in the time-dependent Aharonov-Bohm effect \cite{MS2014}.
Their paper was written as a sequel to previous influential paper by Singleton and 
Vagenas \cite{SV2013}. Based on the 4-dimensional Stokes theorem, they
insisted that, in the time-dependent Aharonov-Bohm effect, the contribution 
of the time-dependent vector potential to the AB-phase (more precisely, 
its time-dependent part) is precisely cancelled by the effect of the induced electric 
field generated by the time variation of the magnetic field inside the solenoid. 
A little later, Macdougall and Singleton attempted to give additional support to
this conclusion \cite{MS2014}. A little surprisingly, however, they were led to the 
conclusion that the closed line integral of the 4-vector potential in the Minkowski 
space-time is generally gauge non-invariant, and the 4-dimensional Stokes theorem
is likely to be broken in the setting of the time-dependent AB effect. 
First, let us briefly review the outline of their argument below. 

\vspace{1mm}
For clarity, we will work in the ideal setting of an infinitely long solenoid with 
radius $R$, and suppose that, inside the solenoid, there is a uniform but 
time-dependent magnetic field 
$\bm{B} (t) = B (t) \,\bm{e}_z$ directed along the $z$-axis. 
In this case, provided that we are working in the $A_0 = 0$ gauge, 
the vector potential, the magnetic field, and the induced electric field inside 
and outside of the solenoid are respectively given by  
\begin{eqnarray}
 \bm{A} (\bm{x}, t) &=& \left\{ \begin{array}{cc}
 \frac{\rho \,B (t)}{2} \,\,\bm{e}_\phi \ & \ (\rho < R) \\
 \frac{R^2 \,B (t)}{2 \,\rho} \,\,\bm{e}_\phi \ & \ \,(\rho \geq R) , \\
 \end{array} \right.  \\
 \bm{B} (\bm{x}, t) &=& \nabla \times \bm{A} (\bm{x}, t) 
 \ = \ \left\{ \begin{array}{cc}
 B (t) \,\,\bm{e}_z \ & \ (\rho < R) \\
 0 \ & \ (\rho \geq R) , \\
 \end{array} \right. \label{Eq:B} \\
 \bm{E} (\bm{x}, t) &=& - \,\frac{\partial}{\partial t} \,\bm{A} (\bm{x}, t) 
 \ = \ \left\{ \begin{array}{cc}
 - \,\frac{\rho \, \dot{B} (t)}{2} \,\,\bm{e}_\phi \ & \ (\rho < R) \\
 - \,\frac{R^2 \, \dot{B} (t)}{2 \,\rho} \,\,\bm{e}_\phi \ & \ \,(\rho \geq R) . 
 \label{Eq:E} \\
 \end{array} \right.  
\end{eqnarray}
Here, $\bm{e}_\phi$ stands for the unit vector along the azimuthal direction, 
while $\dot{B} (t) \equiv \frac{\partial}{\partial t} \,B(t)$ represents the
time variation of the magnetic field. The 4-dimensional Stokes theorem 
is customarily expressed in the following form
\begin{equation}
 \oint_{\partial C} A_\mu \,d x^\mu \ = \ - \,\frac{1}{2} \, \int_C \,
 F_{\mu \nu} \,d x^\mu \wedge d x^\nu ,
\end{equation}
where $\wedge$ stands for the wedge product in the differential form
notation, while $\partial C$ stands for a closed space-time loop in the 4-dimensional 
Minkowski space, and $C$ is the 2-dimensional area surrounded by $\partial C$.
Provided that the 4-dimensional Stokes theorem holds, the time-dependent AB phase 
shift is given by either of the following expressions,
\begin{eqnarray}
 \Delta \phi^{(I))}_{AB} &=& - \,e \,\oint \,A_\mu \,d x^\mu , \\
 \Delta \phi^{(II)}_{AB} &=& \,e \,\,\,\frac{1}{2} \,\iint \,
 F_{\mu \nu} \,d x^\mu \wedge d x^\nu .
\end{eqnarray}
Note that we denote the electron charge by $e \, (\,< 0)$ in the present paper.
 (The natural unit $c = \hbar = 1$ is used throughout the paper.) 
Macdougall and Singleton emphasize that the second of the above expression 
$\Delta \phi^{(II)}_{AB}$ is manifestly gauge invariant, since it is expressed in 
terms of the electromagnetic fields alone. Based on this 2nd expression
$\Delta \phi^{(II)}_{AB}$, they repeated the following manipulation 
first developed by Singleton and Vagenas, and then concluded that
the time-dependent part of the AB-phase shift is precisely cancelled by the effect 
of the induced electric field,
\begin{eqnarray}
 \Delta \phi^{(II)}_{AB} &=&
 \frac{e}{\hbar} \,\int \,F \nonumber \\
 &=& e \,\int \left\{
 ( E_x \,d x + E_y \,d y \ + \ E_z \, dz ) \,\wedge dt \ + \ 
  B_x \, d y \wedge d z + B_y \, d z \wedge d x +
  B_z \, d x \wedge d y \right\} \nonumber \\
  &=& e \,\oint \left( - \,\frac{\partial}{\partial t} \,\bm{A} \right) 
  \cdot d \bm{x} \,d t \ + \ 
  e \,\int \bm{B} \cdot d \bm{S} \nonumber \\
  &=& - \,e \,\oint \bm{A} \cdot d \bm{x} \ + \ 
  e \,\int \nabla \times \bm{A} \cdot d \bm{S} \nonumber \\
  &=& - \,e \,\oint \bm{A} \cdot d \bm{x} \ + \ 
  \frac{e}{\hbar} \,\oint \bm{A} \cdot d \bm{x} \ = \ 0.
\end{eqnarray}

\vspace{2mm}
What is new in the paper by Macdougall and Singleton as compared with the
previous work \cite{SV2013} is that they clearly recognize and emphasize that, 
if they work in the 1st expression $\Delta \phi^{(I)}_{AB}$ for the AB phase shift, 
no such cancellation would occur. 
In fact, as long as they work in the $A^0 = 0$ gauge, no electric field
appears in the expression $\Delta \phi^{(I)}_{AB}$, which in turn indicates that
the cancellation due to the electric field can never be expected.
This motivates them to think that, to incorporate the effect of the induced electric field,
they need to switch to a gauge that is different from the $A^0 = 0$ gauge.
Specifically, they proposed to work in a gauge that can be obtained from the original
$A^0 = 0$ gauge by carrying out the following gauge transformation
\begin{equation}
 A_\mu (x) \ \rightarrow \ A_\mu (x) \ - \ \partial_\mu \chi (x), 
 \ \ \ \mbox{with} \ \ \ 
 \chi (x) \ = \ - \,K \,\,\frac{R^2 \, B(t) \,\phi}{2} ,
\end{equation}
where $K$ is supposed to be a constant within the range $0 \leq K \leq 1$.
Note that the above gauge transformation is the so-called singular or multi-valued
gauge transformation. (For the delicacy of the multi-valued gauge transformation, 
see \cite{WakaV2025}, for example.)
Outside the solenoid, the new gauge potential obtained through this gauge transformation 
takes the following form : 
\begin{equation}
 A^0_{out} \ = \ K \,\,\frac{R^2 \,\dot{B} (t) \,\phi}{2}, \ \ \ 
 \bm{A}_{out} \ = \ (1 - K) \,\,\frac{R^2 \,B (t)}{2 \,\rho} \,\bm{e}_\phi ,
 \ \ \  \mbox{for} \ \ \rho \, > \, R. \label{Eq:A0AV}
\end{equation}
Just to be sure, let us calculate the electric and magnetic fields outside the solenoid
from the above vector potential. They are given by
\begin{eqnarray}
 \bm{E}_{out} &=& - \,\nabla A^0_{out} \ - \ \frac{\partial}{\partial t} \,\bm{A}_{out}
 \nonumber \\
 &=& \left\{ \,- \,K \,\frac{R^2 \,\dot{B} (t)}{2 \,\rho} \ - \ (1 - K) \,
 \frac{R^2 \, \cdot{B} (t)}{2 \,\rho} \,\right\} \,\bm{e}_\phi
 \ = \ - \,\frac{R^2 \,\dot{B} (t)}{2 \,\rho} \,\bm{e}_\phi, \label{Eq:E_out} \\
 \bm{B}_{out} &=& \nabla \times \bm{A}_{out} \nonumber \\
 &=& \frac{1}{\rho} \,\left\{ \,\frac{\partial}{\partial \rho} \,
 \left[ \,\rho \,(1 - K) \,\frac{R^2 \,B (t)}{2 \,\rho} \right] \right\} \,\bm{e}_z 
 \ = \ 0, \label{Eq:B_out}
\end{eqnarray}
which confirms that the electric and magnetic fields outside the solenoid are
intact under the gauge transformation, as it should be. (As a matter of course,
the same can be said also for the electric and magnetic fields inside
the solenoid.)

\vspace{2mm}
By using the expressions for $A^0_{out}$ and $\bm{A}_{out}$ given by 
Eq.(\ref{Eq:A0AV}), Macdougall and Singleton next evaluate the 1st expression 
for the AB phase shift given by
\begin{equation}
 \Delta \phi^{(I)}_{AB} \ = \ - \,e \,\left\{ \,
 \int \,A^0_{out} (\bm{x}, t) \, dt \ - \ \oint \,\bm{A}_{out} (\bm{x}, t) \cdot d \bm{x}
 \,\right\} .
\end{equation}
They proceed as follows by assuming a circular path with the radius $\rho$.
For the infinitesimal time interval $\Delta t$, by using the relation
$d \bm{x} = \rho \,\Delta \phi \,\bm{e}_\phi$, the contribution to the above
integrals is given by
\begin{eqnarray}
 \Delta A^0_{out} \,\Delta t \ - \ \Delta \bm{A}_{out} \cdot d \bm{x}
 \ &=& \ K \,\,\frac{R^2 \Delta B \, \rho \,\Delta \phi}{2 \,\Delta t} \,dt \ - \ 
 (1 - K) \,\,\frac{R^2 \,\Delta B \,\Delta \phi}{2 \,\rho} \nonumber \\
 \ &=& \ (2 \,K - 1) \,\frac{R^2 \,\Delta B \,\Delta \phi}{2} .
\end{eqnarray}
Then, the variation of the AB phase shift $\Delta \phi^{(I)}_{AB}$ during
the infinitesimal time period $\Delta t$ becomes
\begin{equation}
 \delta (\Delta \phi^{(I)}_{AB} ) \ = \ - \,(2 \,K - 1) \,
 \frac{R^2 \,\Delta B \,\delta \phi}{2} ,
\end{equation}
After integration over time, the AB phase $\Delta \phi^{(I)}_{AB}$ is therefore 
given by
\begin{equation}
 \Delta \phi^{(I)}_{AB} \ = \ - \,e \,\,(2 \,K - 1) \,
 \int \,\frac{R^2 \,\Delta B \,\Delta \phi}{2}
\end{equation}
Based on this manipulation, they claim that the above answer for the time-dependent
AB phase shift based on the expression $\Delta \phi^{(I)}_{AB}$ coincides with
the prediction $\Delta \phi^{(II)}_{AB} = 0$ obtained from the 2nd expression 
$\Delta \phi^{(II)}_{AB}$ only when the parameter $K$ is chosen to be $1 / 2$.  
This amounts to claiming that, for a general value of $K$, 
the 4-dimensional Stokes theorem is broken : 
\begin{equation}
 \Delta \phi^{(I)}_{AB} \ \neq \ \Delta \phi^{(II)}_{AB} \ \ \ \ \mbox{for} \ \ 
 K \neq 1 / 2 . 
\end{equation}
Summarizing the main conclusions of their analysis, they are

\begin{itemize}
\item 4-dimensional Stokes theorem holds only in the $K = 1/2$ gauge.
\item The expression $\Delta \phi^{(II)}_{AB}$, which is expressed with the electric 
and magnetic fields is gauge invariant, but the expression $\Delta \phi^{(I)}_{AB}$,
which is written as a space-time closed integral of the vector potential,
generally depends on the choice of gauge.
\end{itemize}

\vspace{1mm}
We feel that it is a conclusion that is not easy to accept.
We suspect that the reason for the above peculiar conclusion would be due to
the imperfect treatment of the multi-valued gauge transformation.
In fact, in the next section, we shall verify that the expression $\Delta \phi^{(I)}_{AB}$
is definitely gauge invariant even under the above multi-valued gauge transformation 
at variance with their claim.

\section{Gauge invariance of $\Delta \phi^{(I)}_{AB}$ under the multi-valued gauge transformation}
\label{section3}

\begin{figure}[H]
\begin{center}
\includegraphics[width=5.5cm]{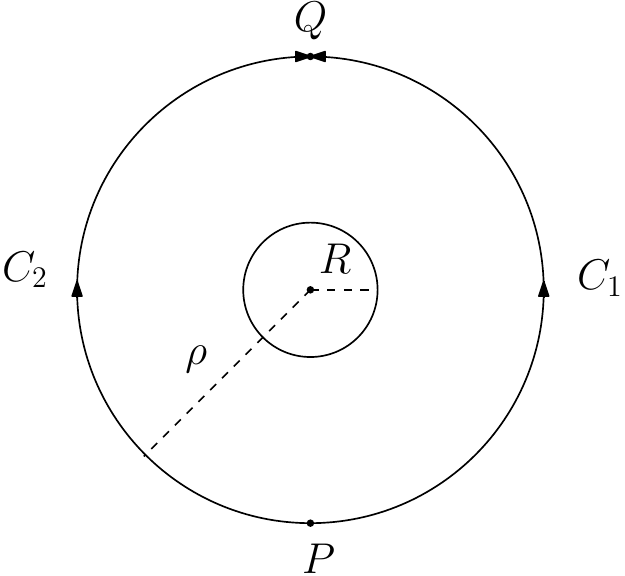}
\caption{A schematic picture which shows that the two electrons emitted from the
point $P$ travel along the semicircles $C_1$ and $C_2$ and they re-encounter at
the point $Q$.}
\label{Fig:fig1}
\end{center}
\end{figure}

For pedagogical reasons, we briefly remind readers of the standard argument to show 
the gauge invariance of the expression $\Delta \phi^{(I)}_{AB}$, which implicitly
assumes regular or single-valued gauge transformations.  
For simplicity, the two electron beams are supposed to be emitted from the point $P$
to the opposite direction, and they respectively travel along the semicircle paths
$C_1$ and $C_2$ as illustrated in Fig.\ref{Fig:fig1}. 

\vspace{1mm}

In this case, the AB phase shift is represented as
\begin{equation}
 \Delta \phi^{(I)}_{AB} \ = \ 
 - \,e \,\oint_{C_1 - C_2} \, A_\mu (x) \,d x^\mu \ = \ 
 \,\Delta \phi_{AB} (C_1) \ - \ \Delta \phi_{AB} (C_2),
\end{equation}
with
\begin{eqnarray}
 \Delta \phi_{AB} (C_1) &=& - \,e \,\int_{C_1} \,A_\mu (x) \,d x^\mu \\
 \Delta \phi_{AB} (C_2) &=& - \,e \,\int_{C_2} \,A_\mu (x) \,d x^\mu
\end{eqnarray}
Under a regular gauge transformation $A_\mu (x) \ \rightarrow \ A_\mu (x) - 
\partial_\mu \chi (x)$,
$\Delta \phi_{AB} (C_1)$ and $\Delta \phi_{AB} (C_2)$ respectively transform as
\begin{eqnarray}
 \Delta \phi_{AB} (C_1) &\stackrel{G.T.}{\rightarrow}& - \,e \,\left\{\, 
 \int_{C_1} \,A_\mu (x) \, d x^\mu \ - \ 
 \int_{C_1} \,\partial_\mu \chi (x) \,d x^\mu \,\right\} \nonumber \\
 &=& - \,e \,\int_{C_1} \,A_\mu (x) \,d x^\mu \ + \ 
 e \,\left[\, \chi (Q) \ - \ \chi (P) \,\right], \\
 \Delta \phi_{AB} (C_2) &\stackrel{G.T.}{\rightarrow}& - \, \,\left\{\, 
 \int_{C_2} \,A_\mu (x) \, d x^\mu \ - \ 
 \int_{C_2} \,\partial_\mu \chi (x) \,d x^\mu \,\right\} \nonumber \\
 &=& - \,e \,\int_{C_2} \,A_\mu (x) \,d x^\mu \ + \ 
 e \,\left[\, \chi (Q) \ - \ \chi (P) \,\right] .
\end{eqnarray}
Taking the difference between the two expressions, we therefore obtain
\begin{equation}
 \Delta \phi^{(I)}_{AB} \ = \ \Delta \phi_{AB} (C_1) \ - \ \Delta \phi_{AB} (C_2)
 \ \stackrel{G.T.}{\rightarrow} \ - \,e \, \oint_{C_1 - C_2} \,A_\mu (x) \,d x^\mu,
\end{equation}
which shows that the expression $\Delta \phi^{(I)}_{AB}$ is certainly invariant 
under regular gauge transformation.
As shown in \cite{WakaST2025}, an explicit calculation based on the expression 
$\Delta \phi^{(I)}_{AB}$ predicts that
\begin{equation}
 \Delta \phi^{(I)}_{AB} \ = \ - \,e \,\oint_{C_1 - C_2} \,A_\mu (x) \, d x^\mu 
 \ = \ e \,\,\frac{1}{T} \, \int_0^T \,\Phi (t) \,d t.
\end{equation}
Here, the electron beams are supposed to be emitted at the initial time $t_i = 0$
from the point $P$, and re-encounter at the point $Q$ at the time $t_f = T$.

\begin{figure}[H]
\begin{center}
\includegraphics[width=5.5cm]{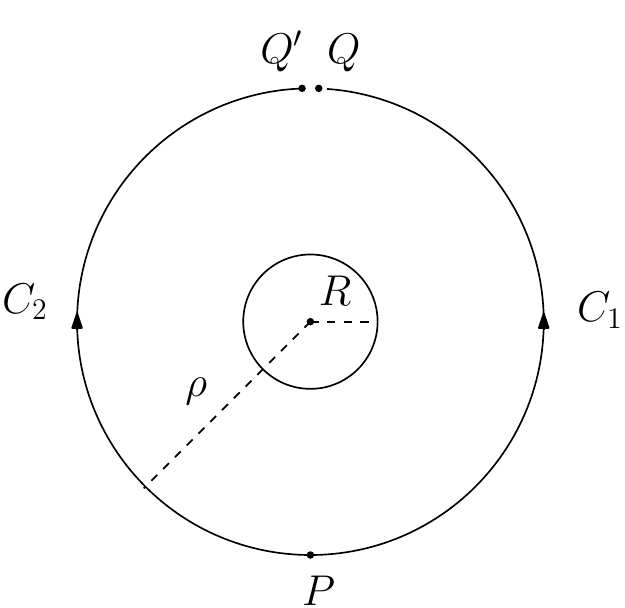}
\caption{A schematic picture which shows that the two electrons emitted from the
point $P$ travel along the semicircles $C_1$ and $C_2$ and they re-encounter at
the points $Q$ and $Q^\prime$. Here, $Q$ and $Q^\prime$ should formally be 
treated as different points because of the non-periodicity of the electron wave 
function in the multi-valued gauge.}
\label{Fig:fig2}
\end{center}
\end{figure}

\vspace{2mm}
Now, let us see what happens if we turn to the multi-valued gauge generated 
by the gauge function $\chi = - \,K \, \Phi (t) \, \phi / ( 2 \,\pi )$
with $\Phi (t) = \pi \,R^2 \, B (t)$. 
The new gauge potential $(A^{\prime 0}, \bm{A}^\prime)$ obtained through this 
gauge transformation is given by
\begin{eqnarray}
 A^{\prime 0} \ = \ A^0 \ - \ \frac{\partial}{\partial t} \,\chi, \ \ \ 
 \bm{A}^\prime \ = \ \bm{A} \ + \ \nabla \chi .
\end{eqnarray}
A straightforward calculation shows that
\begin{eqnarray}
 A^{\prime 0} &=& K \,\,\frac{\dot{\Phi} (t)}{2 \,\pi} \,\phi , \\
 \bm{A}^\prime &=& \left\{ \begin{array}{cc}
 \frac{\Phi (t)}{2 \,\pi} \,\left( \frac{\rho}{R^2} \ - \ \frac{K}{\rho} \right) \,\bm{e}_\phi
 \ & \ ( \rho < R) \\
 (1 - K) \,\,\frac{\Phi (t)}{2 \,\pi \,\rho} \,\,\bm{e}_\phi \ & \ \,\,
 ( \rho \geq R) , \end{array}
 \right.
\end{eqnarray}
For confirmation, one may evaluate the electric and magnetic fields corresponding to
this new gauge potential.  One finds that
\begin{eqnarray}
 \bm{E}^\prime (\bm{x}, t) &=& 
 - \,\nabla A^{\prime 0} \ - \ \frac{\partial}{\partial t} \,\bm{A}^\prime \ = \  
 \left\{ \begin{array}{cc}
 - \,\frac{\rho \,\dot{\Phi} (t)}{2 \,\pi \,R^2} \,\bm{e}_\phi \ & \ ( \rho < R) \\
 - \,\frac{\dot{\Phi} (t)}{2 \,\pi \,\rho} \,\bm{e}_\phi \ & \ 
 ( \rho \geq \ R) \\
 \end{array} \right. \\
 \bm{B}^\prime (\bm{x}, t) &=& \nabla \times \bm{A}^\prime \ = \ 
 \left\{ \begin{array}{cc}
 B(t) \,\bm{e}_z \ & \ 
 (\rho < R) \\
 0 \ & \ (\rho \geq R) \\
 \end{array} \right.
\end{eqnarray}
By comparing these with the corresponding expressions Eqs.(\ref{Eq:B}) and 
(\ref{Eq:E}) in the original $A^0 = 0$ gauge, one
can convince that the electromagnetic fields are certainly
independent of the gauge choice. After these practices, we shall now 
elucidate the relation between the AB phase shift $\Delta \phi^{(I)}_{AB}$ obtained in the 
original $A^0 = 0$ gauge and that in the new gauge. 
First, we recall an important fact that, under the multi-valued gauge transformation, 
the familiar $2 \,\pi$ periodicity of the 
electron's wave function with respect to the azimuthal angle $\phi$ is lost \cite{WakaV2025}. 
In fact, under the multi-valued gauge transformation
$\chi (x) = - \,K \, \Phi (t) \, \phi / ( 2 \,\pi )$, the electron wave function $\psi (x)$
in the original regular gauge is transformed as
\begin{equation}
 \psi (x) \ \rightarrow \ \psi^\prime (x) \ = \ e^{\,- \,i \,e \,\chi (x)} \,\psi (x)
 \ = \ e^{\,i \,e \,K \,\frac{\Phi (t)}{2 \,\pi} \,\phi}.
\end{equation}
This gives
\begin{eqnarray}
 \psi^\prime (\rho, \phi = \pi, t) \ &=& \ e^{\,+ \,\frac{1}{2} i \,e \,K \,\Phi (t)} \,\, 
 \psi (\rho, \phi = + \,\pi, t) \\
 \psi^\prime (\rho, \phi = - \,\pi, t) \ &=& \ e^{\,- \,\frac{1}{2} i \,e \,K \,\Phi (t)} \,\,
 \psi (\rho, \phi = - \,\pi, t) .
\end{eqnarray}
Since the electron wave function in the original regular gauge has a $2 \,\pi$
periodicity and continuous at $\phi = \pi$ and $\phi = - \,\pi$, which dictates that
$\phi (\rho, \phi = + \,\pi, t) = \phi (\rho, \phi = - \,\pi, t)$, we find that
\begin{equation}
 \psi^\prime (\rho, \phi = - \,\pi, t) \ = \ e^{\,- \,i \,e \,K \,\Phi (t)} \,
 \psi^\prime (\rho, \phi = + \,\pi, t) .
\end{equation}
This means that, for $K \neq 0$, the $2 \,\pi$ periodicity of the electron wave function
is lost in the multi-valued gauge.
Although the AB phase shift $\Delta \phi^{(I)}_{AB}$ is still given by the expression
$\Delta \phi^{(I)}_{AB} \ = \ \Delta \phi_{AB} (C_1) \ - \ \Delta \phi_{AB} (C_2)$,
in view of the non-periodicity of the electron wave function at
$\phi = \pi$ and $\phi = - \,\pi$, $Q$ and $Q^\prime$ must formally be
treated as different points. 
Now, with the use of relation $A_\mu^\prime (x) = A_\mu (x) - \partial_\mu \chi (x)$, 
the line integral along the path $C_1$ is expressed as
\begin{eqnarray}
 \Delta \phi_{AB} (C_1) &=& - \,e \,\int_{C_1} \,A_\mu (x) \, d x^\mu \nonumber \\
 &=& - \,e \,\left\{ \int_{C_1} \,A^\prime_\mu (x) \,d x^\mu \ + \ 
 \int_{C_1} \,\partial_\mu \chi (x) \,d x^\mu \right\} \nonumber \\
 &=& - \,e \,\int_{C_1} \,A^\prime_\mu (x) \,d x^\mu \ - \ 
 \left[ \chi (Q) - \chi (P) \right].
\end{eqnarray}
Similarly, the line integral along the path $C_2$ is given as
\begin{eqnarray}
 \Delta \phi_{AB} (C_2) &=& - \,e \,\int_{C_2} \,A_\mu (x) \, d x^\mu \nonumber \\
 &=& - \,e \,\int_{C_2} \,A^\prime_\mu (x) \,d x^\mu \ - \ 
 \left[ \chi (Q^\prime) - \chi (P) \right].
\end{eqnarray}
This gives
\begin{equation}
 \Delta \phi_{AB} (C_1) \ - \ \Delta \phi_{AB} (C_2) \ = \ 
 - \,e \,\oint_{C_1 - C_2} \,A^\prime_\mu (x) \,d x^\mu \ + \ 
 e \,\left[ \chi (Q^\prime) - \chi (Q) \right]. \label{Eq:phi_C1C2}
\end{equation}
A critical observation is that that $\chi (Q^\prime) - \chi (Q) \neq 0$
due to the non-periodicity of the electron wave function in the multi-valued gauge.
(See Fig.\ref{Fig:fig2}.)

\vspace{1mm}

Now, let us look into the r.h.s. of Eq.(\ref{Eq:phi_C1C2}).
To avoid complications, here we assume that the electron on the semi-circle $C_1$
moves with the constant angular velocity $+ \,\omega_0$, whereas the electron on
the semi-circle $C_2$ moves with constant angular velocity $- \,\omega_0$.
The initial time of this motion is set to be $t_i = 0$, while the arrival time
is taken to be $t_f = T$. This also means that the relation $\omega_0 \,T = \pi$ holds. 
(To be more rigorous, if the uniform magnetic field inside the solenoid varies over
time, an induced electric field is generated even outside the solenoid. 
The Lorentz force due to this electric field necessarily
induces time variation on the electron's angular velocity. 
Surprisingly, however, it can be shown that the answers to be obtained below
in the constant angular velocity ansatz are not altered even after taking account of 
the effect of the induced electric field \cite{Gao2025}. )

\vspace{3mm}
Let us first investigate the line integral of the vector potential $A^\prime_\mu (x)$
along the right-side path $C_1$. We need to calculate
\begin{eqnarray}
 \int_{C_1} \,A^\prime_\mu \,d x^\mu \ = \ \int_{C_1} \,A^{\prime 0} \,d t
 \ - \ \int_{C_1} \,\bm{A}^\prime \cdot d \bm{x}.
\end{eqnarray}
Using the fact that $\phi = \omega_0 \,t$ on $C_1$, we have
\begin{eqnarray}
 \int_{C_1} \,A^{\prime 0} \,d t &=& \int_{C_1} \,K \,\frac{\dot {\Phi} (t)}{2 \,\pi} \,
 \omega_0 \,t \,d t 
 \ = \ K \,\,\frac{1}{2 \,\pi} \,\omega_0 \,\int_0^T \,\dot{\Phi} (t) \,t \,d t \nonumber \\
 &=& K \,\,\frac{1}{2 \,\pi} \,\omega_0 \,\left\{\, \Bigl. \Phi (t) \,t \,\,\Bigr\vert^{t = T}_{t = 0} 
 \ - \ \int_0^T \,\Phi (t) \,d t \,\right\}.
\end{eqnarray}
By using the relation $\omega_0 = \pi / T$, this gives
\begin{equation}
 \int_{C_1} \,A^{\prime 0} \, d t \ = \ \frac{1}{2} \,K \,\Phi (T) \ - \ 
 \frac{1}{2} \,K \,\,\frac{1}{T} \,\int_0^T \,\Phi (t) \,d t. \label{Eq:A0_C1}
\end{equation}
Next, by using that $d \bm{x} = \dot{\bm{x}} \,d t = \rho \,\omega_0 \,\bm{e}_\rho \, d t$,
we proceed as
\begin{eqnarray}
 \int_{C_1} \,\bm{A}^\prime \cdot d \bm{x} &=&
 \int_0^T \,(1 - K ) \,\frac{\Phi (t)}{2 \,\pi \,\rho} \,\,\bm{e}_\phi \cdot 
 \rho \,\omega_0 \,\bm{e}_\phi \, d t \nonumber \\
 &=& \int_0^T \,(1 - K ) \,\frac{1}{2 \,\pi} \,\omega_0 \,\int_0^T \,\Phi (t) \,d t
 \ = \ \frac{1}{2} \,(1 - K) \,\,\frac{1}{T} \,\int_0^T \,\Phi (t) \, d t . \label{Eq:AV_C1}
\end{eqnarray}
Combining Eqs.(\ref{Eq:A0_C1}) and (\ref{Eq:AV_C1}), we obtain
\begin{eqnarray}
 \int_{C_1} \,A^\prime_\mu (x) \,d x^\mu &=& 
 \frac{1}{2} \,K \, \Phi (T) \ - \ \frac{1}{2} \,\,\frac{1}{T} \,\int_0^T \,\Phi (t) \,d t.
 \label{Eq:AL_C1}
\end{eqnarray}
Next, using $\chi = - \,K \,\Phi (t) \,\phi /(2 \,\pi)$ and $\phi = \omega_0 \,t$
on $C_1$, we find that
\begin{equation}
 \chi (P) \ = \ 0, \ \ \ \chi (Q) \ = \ - \,K \,\frac{\Phi (T)}{2 \,\pi} \,\pi 
 \ = \ - \,\frac{1}{2} \,K \,\Phi (T) .  \label{Eq:PQ_C1}
\end{equation}
Inserting (\ref{Eq:AL_C1}) and (\ref{Eq:PQ_C1}) into (\ref{Eq:phi_C1C2}), we get
\begin{equation}
 \Delta \phi_{AB} (C_1) \ = \ \frac{1}{2} \,\,e \,\,\frac{1}{T} \,\,\int_0^T \,\Phi (T) \,d t ,
 \label{Eq:phi_t_C1}
\end{equation}
which turns out to be independent of the parameter $K$. 

\vspace{2mm}
By noting that $\phi = - \,\omega_0$ on $C_2$, $\Delta \phi_{AB} (C_2)$ can 
similarly be calculated. We obtain
\begin{eqnarray}
  \int_{C_2} \,A^{\prime 0} \, d t &=& - \,\frac{1}{2} \,\,K \,\Phi (T) \ + \ 
  \frac{1}{2} \,\,K \,\,\frac{1}{T} \,\int_0^T \,d t, \\
  \int_{C_2} \,\bm{A}^\prime \cdot d \bm{x} &=& - \,\frac{1}{2} \,\,
  (1 - K) \,\,\frac{1}{T} \,\,\int_0^T \,\Phi (t) \,d t .
\end{eqnarray}
Combining these, we get
\begin{equation}
 \int_{C_2} \,A^\prime_\mu (x) \,d x^\mu \ = \ - \,\frac{1}{2} \,K \,\Phi (T) 
 \ + \ \frac{1}{2} \,\,\frac{1}{T} \,\int_0^T \,\Phi (t) \,d t.
\end{equation}
Using the relations $\chi = - \,K \,\frac{\Phi (t)}{2 \,\pi} \,\phi$ and $\phi = - \,\omega_0 \,t$
on $C_2$, we find that that
\begin{equation}
 \chi (P) \ = \ 0, \ \ \ \chi (Q^\prime) \ = \ - \,K \,\frac{\Phi (T)}{2 \,\pi} \,(- \,\pi)
 \ = \ \frac{1}{2} \,K \,\Phi (T).
\end{equation}
This gives
\begin{equation}
 \Delta \phi_{AB} (C_2) \ = \ - \,\frac{1}{2} \,\,e \,\,\frac{1}{T} \,\,\int_0^T \,\Phi (t) \, d t.
 \label{Eq:phi_t_C2}
\end{equation}

Combining (\ref{Eq:phi_t_C1}) and (\ref{Eq:phi_t_C2}), we are thus led to 
the answer below, which is independent of the parameter $K$,
\begin{eqnarray}
 \Delta \phi^{(I)}_{AB} \ &=& \ \Delta \phi_{AB} (C_1) \ - \ \Delta \phi_{AB} (C_2)
 \ = \ e \,\,\frac{1}{T} \,\int_0^T \,\Phi (t) \,d t.
\end{eqnarray}
This confirms that we get the same AB phase shift even though we work in the 
multi-valued gauge. The crucial point is that, in the multi-valued gauge, we must pay 
careful attention to the non-periodicity of the electron wave function with respect 
to the azimuthal angle $\phi$. If this feature is handled correctly, the  expression 
$\Delta \phi^{(I)}_{AB}$ given as a closed line integral of the 4-vector potential
is definitely a gauge invariant quantity at variance with the claim by 
Macdougall and Singleton \cite{MS2014}.

\vspace{1mm}
\section{On the contribution of kinetic phase shift to the time-dependent AB phase}
\label{section4}

Recently, the importance of the contribution of the so-called kinetic phase shift 
to the time-dependent AB effect has been gradually recognized. 
Especially enlightening is a simple analytical treatment by Gao \cite{Gao2025}. 
The analysis starts with the familiar WKB ansatz in which the phase change of
the electron wave function along its space-time trajectory $\bm{x} (t)$ is expressed as
\begin{equation}
 \Delta \phi_{total} \ = \ \int_{t_i}^{t_f} \,\left[\, \frac{1}{2} \,m \,\bm{v}^2 \ + \ 
 e \,\bm{A} (\bm{x}, t) \cdot \bm{v} (\bm{x}, t) \ - \ e \,A^0 (\bm{x}, t) \,\right] \,
 d t. 
\end{equation}
This means that the total phase change $\Delta \phi_{total}$ along the electron's
trajectory $\bm{x} (t)$ is generally given as a sum of the usual AB phase shift 
$\Delta \phi_{AB}$ represented as
\begin{equation}
 \Delta \phi_{AB} \ = \ \int_{t_i}^{t_f} \,\left[\, e \,\bm{A} (\bm{x}, t) \cdot 
 \bm{v} (\bm{x}, t) \ - \ e \,A^0 (\bm{x}, t) \,\right] \, d t ,
\end{equation}
and the kinetic phase shift $\Delta \phi_{kinetic}$ given by
\begin{equation}
 \Delta \phi_{kinetic} \ = \ \int_{t_i}^{t_f} \,\frac{1}{2} \,m \,v^2 \, d t.
\end{equation}
In the following, we briefly explain the outline of Gao's arguments \cite{Gao2025}.

\vspace{2mm}
Let us start with the equation of motion of the electron moving under the
influence of external electromagnetic fields : 
\begin{equation}
 m \,\frac{d \bm{v}}{d t} \ = \ e \,\left[\, \bm{E} \ + \ \bm{v} \times \bm{B} \,\right].
 \label{Eq:equation_of_motion}
\end{equation}
In our present setting, the electron is supposed to move on the $xy$-plane,
so that the orbital angular momentum of the electron has only the $z$-component.
Expressing this $z$ component of the electron orbital angular momentum as $L$,
its time dependence is controlled by the following equation of motion
\begin{equation}
 \frac{d}{d t} \,L \ = \ e \,\left[ \,\bm{x} \times 
 \left( \bm{E} + \bm{v} \times \bm{B} \right) \,\right]_z .
\end{equation}
The r.h.s. of the above equation is nothing but the torque due to the
Lorentz force acting on the electron.
If we express the above equation with the use of the  cylindrical coordinates
$\bm{x} = (\rho, \phi, z)$, it takes the following form
\begin{equation}
 \frac{d}{d t} \,L \ = \ \,e \,\rho \, E_\phi \ - \ e \,\rho \,v_\rho \,B_z . 
\end{equation}
Here, for simplicity, we assume that the two electron beams are emitted from 
the starting point $P$ of Fig.2 to the opposite direction along the semicircles 
$C_1$ and $C_2$, which are located outside the solenoid, and they respectively 
propagate along these semicircles $C_1$ and $C_2$.

\vspace{2mm}
Noting the fact that the electric and magnetic fields outside the solenoid are given by
\begin{equation}
 E_\phi (\bm{x}, t) \ = \ - \frac{1}{2 \,\pi \,\rho} \,\frac{d}{d t} \,\Phi (t), \ \ \ 
 B_z (\bm{x}, t) \ = \ 0 \ \ \ \mbox{for} \ \ \ \rho > R,
\end{equation}
we immediately obtain the following relation. 
\begin{equation}
 \frac{d}{d t} \,L (t) \ = \ - \,\frac{e}{2 \,\pi} \,\frac{d}{d t} \,\Phi (t).
\end{equation}
Incidentally, with the use of the relation $x = \rho \,\cos \phi$ and $y = \rho \,\sin \phi$,
the electron's angular momentum $L$ can be expressed as
\begin{equation}
 L \ \equiv \ (\bm{x} \times \bm{p})_z \ = \ m \,( x \,\dot{y} - y \,\dot{x})
 \ = \ m \,\rho^2 \,\dot{\phi},
\end{equation}
Since the time derivative of the azimuthal angle $\phi$ is just the electron's
angular velocity $\omega$, i.e. $\omega (t) = \frac{d}{d t} \phi (t)$,
this gives the relation
\begin{equation}
 L (t) \ = \ m \,\rho^2 \,\omega (t).
\end{equation}
By combining this equation and the equation of motion for $L (t)$, we are then
led to the following equation : 
\begin{equation}
 \frac{d}{d t} \,\omega (t) \ = \ - \,\frac{e}{2 \,\pi \,m \,\rho^2} \,\frac{d}{d t} \,
 \Phi (t).
\end{equation}

\vspace{2mm}
\noindent
As shown by Gao, this differential equation for $\omega (t)$ can easily be
solved. The general solution for the electron moving on the semi circle $C_1$
is given by 
\begin{equation}
 \omega_1 (t) \ - \ \omega_1 (0) \ = \ - \,\frac{e}{2 \,\pi \, m \,\rho^2} \,
 \left[ \Phi (t) \ - \ \Phi (0) \right] .
\end{equation}
Similarly, for the electron moving on the semi circle $C_2$, we have
\begin{equation}
 \omega_2 (t) \ - \ \omega_2 (0) \ = \ - \,\frac{e}{2 \,\pi \, m \,\rho^2} \,
 \left[ \Phi (t) \ - \ \Phi (0) \right] .
\end{equation}
In what follows, the initial time when the two electron beams are emitted from the
point $P$ is set as $t_i = 0$, while the time when the two beams re-encounter
on the circle is set as $t_f = T$.
To make it easier to compare with the case of the time-independent magnetic field,
we set the initial angular velocities of the two electron beams as 
\begin{equation}
 \omega_1 (0) \ = \ \omega_0, \ \ \ \omega_2 (0) \ = \ - \,\omega_0.
\end{equation}
Then, $\omega_1 (t)$ and $\omega_2 (t)$ are given by following equations : 
\begin{eqnarray}
 \omega_1 (t) &=& + \,\omega_0 \ - \ \frac{e}{2 \,\pi \,m \,\rho^2} \,
 \left[\, \Phi (t) \ - \ \Phi (0) \right]  \ \ \ \mbox{on} \ \ C_1, \\
 \omega_2 (t) &=& - \,\omega_0 \ - \ \frac{e}{2 \,\pi \,m \,\rho^2} \,
 \left[\,\Phi (t) \ - \ \Phi (0) \right]  \ \ \ \mbox{on} \ \ C_2.
\end{eqnarray}
Using the two relations $\bm{A} (\bm{x}, t) = \frac{\Phi (t)}{2 \,\pi \,\rho} \,
\bm{e}_\phi$ and $\bm{e}_\phi \cdot d \bm{x} = \rho \,d \phi = \rho \,\omega (t) \,d t$,
we therefore get the following equations :
\begin{eqnarray}
 \int_{C_1} \,\bm{A} (\bm{x}, t) \cdot d \bm{x} &=& \int_0^T \, d t \,\,
 \frac{\Phi (t)}{2 \,\pi \,\rho} \,\, \rho \,\omega_1 (t) \ = \
 \frac{1}{2 \,\pi} \,\int_0^T \,d t \,\,\omega_1 (t) \,\Phi (t) \nonumber \\
 &=& 
 \frac{1}{2 \,\pi} \,\int_0^T \, d t \,\left\{ \,+ \,\omega_0 \ - \ \frac{e}{2 \,\pi \,m \,\rho^2} \,
 \left[ \Phi (t) \ - \ \Phi (0) \,\right] \right\} \,\Phi (t) .
\end{eqnarray}
Similarly, we get
\begin{eqnarray}
 \int_{C_2} \,\bm{A} (\bm{x}, t) \cdot d \bm{x}
 \ = \  
 \frac{1}{2 \,\pi} \,\int_0^T \,d t \,
 \left\{ \,- \,\omega_0 \ - \ \frac{e}{2 \,\pi \,m \,\rho^2} \,
 \left[ \Phi (t) \ - \ \Phi (0) \,\right] \right\} \,\Phi (t) .
\end{eqnarray}
Taking the difference of the above two line integrals, we are thus led to
the equation,
\begin{equation}
 \oint_{C_1 - C_2} \,\bm{A} (\bm{x}, t) \cdot d \bm{x} \ = \ 
 \frac{1}{2 \,\pi} \,\int_0^T \,d t \,\,2 \,\omega_0 \,\Phi (t) \ = \ 
 \frac{1}{T} \,\int_0^T \,\Phi (t) \,d t,
\end{equation}
where use has been made of the relation $\omega_0 \,T = \pi$.

\vspace{2mm}
In this way, we find that the desired AB phase is given  by the relation
\begin{equation}
 \phi_{AB} \ = \ e \,\oint_{C_1 - C_2} \,\bm{A} (\bm{x}, t) \cdot d \bm{x}
 \ = \ e \,\ \frac{1}{T} \,\int_0^T \,\Phi (t) \,d t.
\end{equation}
Curiously, it turns out that this answer, which is obtained by taking account of
the Lorentz force due to the induced electric field, precisely coincides with
the answer obtained by neglecting the change of the electron's orbital angular
momentum \cite{WakaST2025}.

\vspace{2mm}
Gao also analyzed the kinetic phase shift $\Delta \phi_{kinetic}$.
He emphasizes that, different from the AB phase shift, the kinetic phase
shift is not a topological quantity, and it is a quantity that critically
depends on the choice of the electron path.
For simplicity, here we consider the case in which the paths of the two electron
beams are taken to be the same as the paths of the AB phase shift, i.e.
the semicircular paths $C_1$ and $C_2$ of Fig.2.
\begin{eqnarray}
 \Delta \phi_{kinetic} &=& e \,\oint_{C_1 - C_2} \,\frac{1}{2} \,m \,v^2 \,d t 
 \ = \ e \,\int_{C_1} \,\frac{1}{2} \,m \,v^2_1 \, d t \ - \ 
 e \,\int_{C_2} \,\frac{1}{2} \,m \,v^2_2 \, d t ,
\end{eqnarray}
Here, $v_1 (t), v_2 (t)$ are given by
\begin{eqnarray}
 v_1 (t) \ = \ \rho \,\omega_1 (t) \ = \ + \,\rho \,\omega_0 \ - \ 
 \frac{e}{2 \,\pi \,m \,\rho} \,\left[ \Phi (t) - \Phi (0) \right] , \\
 v_2 (t) \ = \ \rho \,\omega_2 (t) \ = \ - \,\rho \,\omega_0 \ - \ 
 \frac{e}{2 \,\pi \,m \,\rho} \,\left[ \Phi (t) - \Phi (0) \right] .
\end{eqnarray}
We thus find that
\begin{eqnarray}
 \oint_{C_1 - C_2} \,\frac{1}{2} \,m \,v^2 \,d t &=& 
 \int_0^T \,\,\,\left\{ \,\,\frac{1}{2} \,m \,\left[ + \,\rho \,\omega_0 \ - \ 
 \,\frac{e}{2 \,\pi \,m \,\rho} \,[ \Phi (t) - \Phi (0) ] \right]^2 \right. \nonumber \\
 &\,& \hspace{8mm}
 \left. - \,\frac{1}{2} \,m \,\left[ - \,\rho \,\omega_0 \ - \ 
 \frac{e}{2 \,\pi \,m \,\rho} \,[ \Phi (t) - \Phi (0) ] \right]^2 \right\} \, d t \nonumber \\
 &=& \frac{1}{2} \, m \,\,\int_0^T \,\left\{ + \,\rho^2 \,\omega^2_0 \ + \ 
 \frac{e^2}{(2 \,\pi \,m \,\rho)^2} \,[ \Phi (t) - \Phi (0)]^2 \right. 
 \ - \ \frac{\omega_0 \,e}{\pi \,m} \,[ \Phi (t) - \Phi (0)] \nonumber \\
 &\,& \hspace{16mm} - \,\rho^2 \,\omega^2_0 \ - \ 
 \frac{e^2}{(2 \,\pi \,m \,\rho)^2} \,[ \Phi (t) - \Phi (0)]^2
 \ - \ \left.  
 \frac{\omega_0 \,e}{\pi \,m} \,[ \Phi (t) - \Phi (0)] \,\right\} \, d t
 \nonumber \\
 &=& - \,e \,\,\frac{\omega_0}{\pi} \,\int_0^T \,\left[ \Phi (t) - \Phi (0) \right] \,d t .
\end{eqnarray}
Using the relation $\omega_0 \,T = \pi$ again, we are then led to the relation
\begin{equation}
 \oint_{C_1 - C_2} \,\frac{1}{2} \,m \,v^2 \, d t \ = \ 
 - e \,\,\frac{1}{T} \,\int_0^T \,\Phi (t) \, d t \ + \ \Phi (0) .
\end{equation}
To sum up, if we choose the paths $C_1$ and $C_2$ as in Fig.2, we get
\begin{eqnarray}
 \Delta \phi_{AB} &=& e \,\,\frac{1}{T} \,\int_0^T \,\Phi (t) \, d t \\
 \Delta \phi_{kinetic} &=& - \,e \,\,\frac{1}{T} \,\int_0^T \,\Phi (t) \, d t \ + \ e \,\Phi (0).
\end{eqnarray}
Combining these two results, the total AB phase shift is given by 
\begin{equation}
 \Delta \phi_{total} \ = \ \Delta \phi_{AB} \ + \ \Delta \phi_{kinetic} \ = \ e \,\Phi (0)
\end{equation}
We emphasize that the above analytical answer is obtained 
under the assumption that the electron beams propagate along the semicircular 
paths $C_1$ and $C_2$ of as in Fig.2.
This is due to the good fortune that the induced electric field has an axial
symmetry around the center of solenoid so that the Lorentz force acting on
the electron has only the azimuthal component, which in turn makes it possible for
the two electron beams to continue the circular motion along $C_1$ and $C_2$.
Even so, it is surprising to observe that, among the AB phase shift and the kinetic 
phase shift, the part that depends on the time $T$ is completely cancelled out, 
and only the absolutely time-independent part of the AB phase shift remains. 
It reminds us of the similar cancellation argument by Singleton 
et al.\cite{SV2013},\cite{MS2014}.  
Note, however, that the cancellation argument 
by Singleton et al. is based on the area integral of the electromagnetic field tensor 
which appears in the 4-dimensional Stokes theorem, and such a concept as 
the kinematic phase shift never appeared in their argument.
Undoubtedly, the reason of such a strange coincidence must be explained. 
This is especially so because such a consideration is expected to give some valuable 
hints to settle the longstanding controversy on the cancellation argument in
the time-dependent AB effect \cite{PT1989},\cite{LYGC1992}\nocite{ADC2000}
\nocite{GNS2011}\nocite{JZWLD2017}\nocite{CM2019}\nocite{SV2013}-\cite{MS2014}.  

\vspace{2mm}
As already pointed out, the electron's equation of motion in the presence of the
electromagnetic fields is generally given by Eq.(\ref{Eq:equation_of_motion}).
Actually, in our setting, since the magnetic field is zero outside the solenoid, 
this equation of motion outside the solenoid reduces to a simpler form as follows : 
\begin{equation}
 m \,\frac{d \bm{v}}{d t} \ = \ e \,\bm{E} \ \ \ \ \mbox{for} \ \ \rho \, > R .
\end{equation}
Interestingly, this equation of motion enables us to investigate the time development
of the electron's kinetic energy $\frac{1}{2} \,m \,\bm{v}^2$ in the following manner : 
\begin{equation}
 \frac{d}{d t} \,\left( \frac{1}{2} \,m \,\bm{v}^2 \right) \ = \ 
 m \,\bm{v} \cdot \frac{d \bm{v}}{d t} \ = \ e \,\bm{E} \cdot \bm{v} .
\end{equation}
From this equation, we get
\begin{equation}
 \frac{1}{2} \,m \,\bm{v}^2 \ = \ \int \,e \,\bm{E} \cdot \bm{v} \,d t
 \ = \ \int \,e \,\bm{E} \cdot d \bm{x} ,
 \end{equation}
aside from an integration constant, which does not affect the answer of 
our following analysis.
After integration over time, we obtain
\begin{equation}
  \int \,\frac{1}{2} \,m \,\bm{v}^2 \,d t \ = \ \int \,d t \,
  \left( \int \,e \,\bm{E} \cdot d \bm{x} \right) . \label{Eq:KE_change}
\end{equation}
Curiously, the r.h.s. of the above equation resembles the area integral
of the electric field appearing in the 4-dimensional Stokes theorem. 
Suppose that we evaluate the change of the electron's kinetic energy
along the paths $C_1$ and $C_2$ shown in Fig.\ref{Fig:fig2} based on the 
r.h.s. of the above expression. 
We naturally expect that the answer must be the same as that
of Gao obtained based on the l.h.s. of the above equation. 
In the following, let us check if this conjecture is valid or not.
First, let us investigate the change of the electron's kinetic energy 
along the path $C_1$ in Fig.2 based on Eq.(\ref{Eq:KE_change}).
\begin{eqnarray}
 \int_{C_1} \,\frac{1}{2} \,m \,\bm{v}^2 \,d t &=& 
 \int_{C_1} \, d t \,\int e \bm{E} \cdot d \bm{x} 
 \ = \ \int_0^T \, d t \,\int_0^t \,e \,\bm{E} (\bm{x}, t^\prime) \cdot
 \bm{v} (t^\prime) \, d t^\prime .
\end{eqnarray}
Using
\begin{equation}
 \bm{E} (\bm{x}, t^\prime) \ = \ - \,\frac{1}{2 \,\pi \,\rho} \,
 \dot{\Phi} (t^\prime) \,\bm{e}_\phi , \ \ \ \mbox{for} \ \rho > R ,
\end{equation}
and the relation $\bm{v} (t^\prime) \ = \ \rho \,\omega (t^\prime) \,\bm{e}_\phi$,
we obtain
\begin{equation}
 \bm{E} (\bm{x}, t^\prime) \cdot \bm{v} (t^\prime) \ = \ 
 - \,\frac{1}{2 \,\pi \,\rho} \,\dot{\Phi} (t^\prime) \,\rho \,\omega (t^\prime)
 \ = \ - \,\frac{1}{2 \,\pi} \,\dot{\Phi} (t^\prime) \,\omega (t^\prime),
\end{equation}
Using it, we have
\begin{eqnarray}
 \int_0^t \,\bm{E} (\bm{x}, t^\prime) \cdot \bm{v} (t^\prime) \, d t^\prime
 &=& - \,\frac{1}{2 \,\pi} \,\int_0^t \,\dot{\Phi} (t^\prime) \,\omega (t^\prime) \,
 d t^\prime \nonumber \\
 &=& - \,\frac{1}{2 \,\pi} \,
 \left\{ \Biggl. \,\Phi (t^\prime) \,\omega (t^\prime) \,\Bigr\vert_0^t
 \ - \ \int_0^t \,\Phi (t^\prime) \,\frac{d}{d t^\prime} \,\omega (t^\prime) \,
 d t^\prime \,\right\} \nonumber \\
 &=& - \,\frac{1}{2 \,\pi} \,\left\{ \,\Phi (t) \,\omega (t) \ - \ \Phi (0) \, \omega (0) 
 \ - \ \int_0^t \,\Phi (t^\prime) \,\frac{d}{d t^\prime} \,\omega(t^\prime) 
 \, d t^\prime \,\right\} ,  
\end{eqnarray}
Here, with the use of the relations (62) and (63) and the relations which follow
from those, i.e.
\begin{eqnarray}
 \frac{d}{d t} \,\omega_1 (t) &=& - \,\frac{e}{2 \,\pi \,m \,\rho^2} \,
 \dot{\Phi} (t) \ \ \ \mbox{on} \ C_1, \\
 \frac{d}{d t} \,\omega_2 (t) &=& - \,\frac{e}{2 \,\pi \,m \,\rho^2} \,
 \dot{\Phi} (t) \ \ \ \mbox{on} \ C_2 ,
\end{eqnarray}
we find that
\begin{eqnarray}
 &\,& \int_{C_1} \,\frac{1}{2} \, m \,\bm{v}^2 \, d t \nonumber \\
 &=& 
 e \,\int_0^T \, d t \,\left( - \,\frac{1}{2 \,\pi} \right) \,
 \left\{\, \Phi (t) \,\omega_1 (t) - \Phi (0) \,\omega_1 (0) \ + \ 
 \frac{e}{2 \,\pi \,m \,\rho^2} \,\int_0^t \,
 \Phi (t^\prime) \,\dot{\Phi} (t^\prime) \,d t^\prime \right\} \nonumber \\
 &=& - \,\frac{e}{2 \,\pi} \,\int_0^T \, d t \left\{\,
 \Phi (t) \,\left[ \,\omega_0 \ - \ \frac{e}{2 \,\pi \, m \,\rho^2} \,
 ( \Phi (t) - \Phi (0) ) \right] \ - \ \Phi (0) \,\omega_0 \right. \nonumber \\
 &\,& \hspace{70mm} \left. + \ \frac{e}{2 \,\pi \,m \,\rho^2} \,\int_0^t \,
 \frac{1}{2} \,\frac{d^2}{d t^{\prime 2}} \,\left( \Phi (t^\prime) \right)^2 \,
 d t^\prime \right\} \nonumber \\
 &=& - \,\frac{e}{2 \,\pi} \,\int_0^T \, d t \, \left\{ \,
 \omega_0 \, [ \Phi (t) - \Phi (0) ] \ - \ \frac{e}{2 \,\pi \,m \,\rho^2} \,
 \Phi (t) \, ( \Phi (t) - \Phi (0) ) \right. \nonumber \\
 &\,& \hspace{70mm} \left. + \ \frac{e}{4 \,\pi \,m \,\rho^2} \,
 ( \Phi^2 (t) - \Phi^2 (0) ) \right\} ,
\end{eqnarray}
Similarly, we get
\begin{eqnarray}
 &\,& \int_{C_1} \,\frac{1}{2} \, m \,\bm{v}^2 \, d t \nonumber \\
 &=& 
 e \,\int_0^T \, d t \,\left( - \,\frac{1}{2 \,\pi} \right) \,
 \left\{ \Phi (t) \,\omega_2 (t) - \Phi (0) \,\omega_2 (0) \ + \ 
 \frac{e}{2 \,\pi \,m \,\rho^2} \,\int_0^t \,
 \Phi (t^\prime) \,\dot{\Phi} (t^\prime) \,d t^\prime \right\} \nonumber \\
 &=& - \,\frac{e}{2 \,\pi} \,\int_0^T \, d t \left\{
 \Phi (t) \,\left[ \,- \,\omega_0 \ - \ \frac{e}{2 \,\pi \, m \,\rho^2} \,
 ( \Phi (t) - \Phi (0) ) \right] \ - \,\Phi (0) \,(- \,\omega_0) \right. \nonumber \\
 &\,& \hspace{70mm} \left. + \ \frac{e}{2 \,\pi \,m \,\rho^2} \,\int_0^t \,
 \frac{1}{2} \,\frac{d^2}{d t^{\prime 2}} \,\left( \Phi (t^\prime) \right)^2 \,
 d t^\prime \right\} \nonumber \\
 &=& - \,\frac{e}{2 \,\pi} \,\int_0^T \, d t \, \left\{ \,
 - \,\omega_0 \,[ \Phi (t) - \Phi (0) ] \ - \ \frac{e}{2 \,\pi \,m \,\rho^2} \,
 \Phi (t) \, ( \Phi (t) - \Phi (0) ) \right. \nonumber \\
 &\,& \hspace{70mm} \left. + \ \frac{e}{4 \,\pi \,m \,\rho^2} \,
 ( \Phi^2 (t) - \Phi^2 (0) ) \right\} .
\end{eqnarray}
Combining these two equations, we obtain
\begin{eqnarray}
 \oint_{C_1 - C_2} \,\frac{1}{2} \,m \,\bm{v}^2 \, d t \ &=& \  
 \oint_{C_1} \,\frac{1}{2} \,m \,\bm{v}^2 \, d t \ - \ 
 \oint_{C_2} \,\frac{1}{2} \,m \,\bm{v}^2 \, d t
 \nonumber \\
 &=& - \,\frac{e}{2 \,\pi} \,\int_0^T \, d t \,\,
 \biggl\{ + \,\omega_0 \,[ \Phi (t) - \Phi (0) ] \biggr. \nonumber \\
 &\,& \hspace{20mm} \left. - \,\frac{e}{2 \,\pi \,m \,\rho^2} \,\Phi (t) \,
 ( \Phi (t) - \Phi (0) ) + \frac{e}{4 \,\pi \, m \,\rho^2} \,
 ( \Phi^2 (t) - \Phi^2 (0) ) \right\} \nonumber \\
 &\,& + \,\frac{e}{2 \,\pi} \,\int_0^T \, d t \,\,
 \biggl\{ - \,\omega_0 \,[ \Phi (t) - \Phi (0) ] \biggr. \nonumber \\
 &\,& \hspace{20mm} \left. - \,\frac{e}{2 \,\pi \,m \,\rho^2} \,\Phi (t) \,
 ( \Phi (t) - \Phi (0) ) + \frac{e}{4 \,\pi \, m \,\rho^2} \,
 ( \Phi^2 (t) - \Phi^2 (0) ) \right\} \nonumber \\
 &=& - \,\frac{e}{\pi} \,\omega_0 \,\int_0^T \,d t \,
 \left[ \Phi (t) - \Phi (0) \right] .
\end{eqnarray}
Here, using the relation $\omega_0 = \pi / T$ again, we get
\begin{equation}
 \int_{C_1 - C_2} \,\frac{1}{2} \,m \,\bm{v}^2 \,d t \ = \ 
 - \,e \,\,\frac{1}{T} \,\int_0^T \,\Phi (t) \,d t \ + \ e \,\Phi (0) ,
\end{equation}
which precisely reproduces the answer given by Gao
\begin{equation}
 \Delta \phi_{kinetic} \ = \ e \,\Phi (0) \ - \ 
 e \,\,\frac{1}{T} \,\int_0^T \,\Phi (t) \,d t ,
\end{equation}
Combining it with the answer for the AB phase shift
\begin{equation}
 \Delta \phi_{AB} \ = \ e \,\int_{C_1 - C_2} \,\bm{A} (\bm{x}, t) \cdot d \bm{x}
 \ = \ e \,\,\frac{1}{T} \,\int_0^T \,\Phi (t) \,d t,
\end{equation}
we finally get
\begin{equation}
 \Delta \phi_{total} \ = \ \Delta \phi_{AB} \ + \ \Delta \phi_{kinetic}
 \ = \ e \,\Phi (0) . 
\end{equation}
This shows that there certainly is a cancellation of the time dependence
in the sum of $\Delta \phi_{AB}$ and $\Delta \phi_{kinetic}$. 
Curiously, the above answer for $\Delta \phi_{kinetic}$ is 
obtained based on the r.h.s. of Eq.(79), which resembles the area integral of 
the electric field appearing in the argument by Singleton et al. based on the 
4-dimensional Stokes theorem.
This indicates that, if we blindly add the AB phase shift predicted by Singleton
et al. based on the 4-dimensional Stokes theorem and the kinetic phase
shift resulting from the change of the electron's kinetic energy, there is
a risk of double-counting the effect of the induced electric field.
How should we understand this paradoxical nature of the induced electric field
in the problem of the time-dependent AB effect? 
Our opinions about this question is as follows. 

\vspace{2mm}
In the above explanation, we point out the peculiar similarity between the r.h.s. of 
Eq.(\ref{Eq:KE_change}) and the area integral of the electric field appearing in the 
argument by Singleton et al.\cite{SV2013},\cite{MS2014}
However, it seems to us that there is an important difference between them.
The area integral appearing in the 4-dimensional Stokes theorem 
is slightly more sophisticated quantity, which should be represented as
$\iint \,\bm{E} \cdot d \bm{x} \wedge d t$ with the use of the wedge product 
in the differential form formalism \cite{WakaST2025}.
Furthermore, as explained there, the coordinate variables $\rho, \phi$ 
and $t$ in the 4-dimensional Minkowski space are not completely independent variables.
In fact, as shown by a sophisticated analysis that takes account of these delicate 
features \cite{WakaST2025},
it was demonstrated that there certainly happens a partial cancellation between the
term containing the area integral of the magnetic field and the term containing
the area integral of the induced electric field. 
However, this cancellation is only partial and
the sum of the two pieces eventually reduces to the closed line integral of
the 4-vector potential in the Minkowski space, which amounts to supporting the 
validity of the 4-dimensional Stokes theorem.  
Moreover, even if we tentatively assume that the 4-dimensional Stokes theorem 
is broken, there is no need to use it in the argument of the time-dependent 
AB effect. 
The reason is that, as demonstrated by the argument in \cite{WakaST2025} based
on the fundamental equation of quantum mechanics, i.e. with the use of the
Schr\"{o}dinger equation for the electron moving under the influence of the
time-dependent vector potential, the AB phase shift is certainly given by 
the closed line integral of the 4-vector potential even in the situation where 
the magnetic field inside the solenoid varies over time.
In this way, we come to conclude that the effect of the induced electric field
in the time-dependent AB effect is contained in the kinetic phase shift
not in the area integral of the electric field that appears in the 4-dimensional
Stokes theorem.

\vspace{2mm}
\section{Further effect of the induced electric field in the setting of the time-dependent
AB effect}
\label{section5}

Our analysis so far has revealed the following fact.
Although the cancellation argument of the time-dependent AB phase shift by Singleton 
et al. based on the 4-dimensional Stokes theorem is not necessarily justified, it seems 
that a similar cancellation phenomenon is likely to happen due to the function of
the induced electric field that is embedded in the expression of the kinetic phase shift. 
Does it mean the absence of the time-dependent AB effect, after all?  
Is the function of the induced electric field only to cancel the time-dependence
of the AB phase shift?   
We recall that, in the analysis of the kinetic phase shift explained in the previous
section, the time $t_f = T$ is just stated as representing the time when the two
electron beams ejected from the point $P$ overlap again and re-interface on the circle.
However, where on the circle these two beams re-encounter was not stated clearly.
When the Lorentz force by the induced electric field works to increase the velocity
of the electron moving on the path $C_1$, it works to de-accelerate the electron moving
on the path $C_2$, and vice versa. This means that the re-encountering place
of the two electrons is not necessarily the opposite side of the point $P$ on
the closed circle $C_1 - C_2$. Where on the circle the two electron beams re-encounter
can be found out from the following consideration.

\vspace{2mm}
What plays an important role here are the following two identities : 
\begin{eqnarray}
 \phi_f &=& \int_{C_1} \,d \phi \ = \ \int_0^T \,\omega_1 (t) \,d t
 \ = \ \int_0^T \,\left\{ + \,\omega_0 \ + \ \frac{e}{2 \,\pi \,m \,\rho} \,
 \left[ \Phi (t) - \Phi (0) \right] \right\} \,d t, \\
 \phi_f - 2 \,\pi &=& \int_{C_2} \,d \phi \ = \ \int_0^T \,\omega_2 (t) \,d t
 \ = \ \int_0^T \,\left\{ - \,\omega_0 \ + \ \frac{e}{2 \,\pi \,m \,\rho} \,
 \left[ \Phi (t) - \Phi (0) \right] \right\} \,d t.
\end{eqnarray}
Taking the difference of the two relations above, we have
\begin{equation}
 2 \,\pi \ = \ 2 \,\omega_0 \,\int_0^T \,d t \ = \ 2 \,\omega_0 \,T,
\end{equation}
which just reconfirms the relation $T = \pi / \omega_0$.
On the other hand, taking the sum of the two relations, we get
\begin{equation}
 \phi_f \ = \ \pi \ + \ \frac{e}{2 \,\pi \,m \,\rho} \,\int_0^T \,
 \left[ \Phi (t) \ - \ \Phi (0) \right] \,d t .
\end{equation}
This clearly shows that the re-encountering place $Q$ of the two electron beams
is not just the opposite side of $P$ on the circle but it is specified by
the azimuthal angle $\phi_f$ given by the above equation. Note that this angle
depends not only on the arrival time $T$ of the electron beams but also on
several other parameters, i.e. $e$, $m$ and $\rho$. 
Here, to get an overview of what is expected to be observed, we think it is
instructive to consider one concrete example for the time-dependent magnetic 
flux $\Phi (t)$.

\vspace{2mm}
As an illustrative example, here we consider the 
setting in which the net magnetic flux $\Phi (t)$ is given 
as a sum of the time-independent part and the sinusoidally oscillating
part as
\begin{equation}
 \Phi (t) \ = \ \Phi_0 \ + \ \Phi_1 \,\sin \Omega \,t,
\end{equation}
with $\Phi_0$ and $\Phi_1$ being some time-independent constants.
The analysis so far predicts that the total phase shift, which is the sum of 
the normal AB phase shift and the kinetic phase shift, reduces to
\begin{equation}
 \Delta \phi_{total} \ = \ e \, \Phi (0) \ = \ e \,\Phi_0,
\end{equation}
which is time independent. Note that the interference patterns observed on the 
screen is determined by this time-independent net phase shift. 

\vspace{2mm}
On the other hand, we are also interested in where on the circle the two electron beams 
re-encounter. By using the integration formula
\begin{equation}
 \int_0^T \,\left[ \Phi (t) \ - \ \Phi (0) \right] \, d t \ = \
 - \,\Phi_1 \,\left( \frac{\cos \Omega T}{\Omega} \ - \ \frac{1}{\Omega}
 \right), 
\end{equation}
we find that
\begin{equation}
 \phi_f \ = \ \pi \ - \ \frac{e \,\Phi_1}{2 \,\pi \,m \,\rho} \,\,T \,
 \left( \frac{\cos \Omega T}{\Omega \,T} \ - \ \frac{1}{\Omega \,T}
 \right), \label{Eq:phi_f}
\end{equation}
which clearly shows that $\phi_f$ definitely differs from $\pi$.
For confirmation, it is instructive to inspect some limiting cases.
First, in the limit $\Omega \rightarrow 0$, one can readily verify the 
following behavior
\begin{equation}
 \phi_f \ \rightarrow \ \pi. 
\end{equation}
This is only natural, since this limit corresponds to the case of
familiar time-independent AB-effect. 
On the other hand, in the opposite limit $\Omega \rightarrow \infty$, which
corresponds to the case where the oscillation period is extremely short,
one finds that $\phi_f$  also approaches $\pi$, i.e.
\begin{equation}
 \phi_f \ \rightarrow \ \pi. 
\end{equation}
although, in this case,  $\phi_f$ approaches its limiting value while oscillating 
as a function of $T$.

\begin{figure}[ht]
\begin{center}
\includegraphics[width=13.0cm]{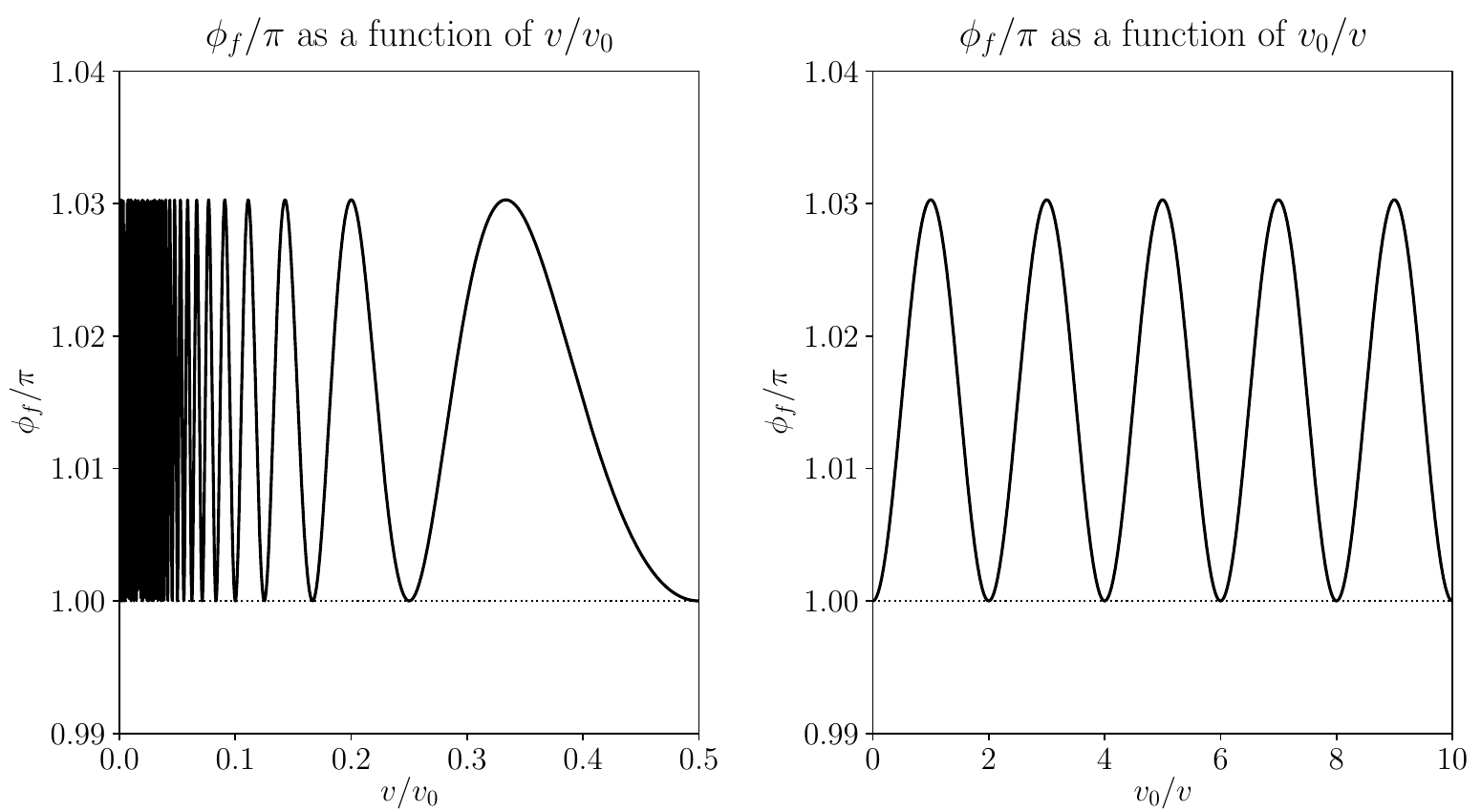}
\caption{The left panel shows the re-encountering angle $\phi_f$ 
in the unit of $\pi$ as a function of the electron velocity ratio $v / v_0$, 
while the right panel shows the
same re-countering angle as a function of the inverse electron velocity ratio
$v_0 / v$. }
\label{Fig:fig3}
\end{center}
\end{figure}

\vspace{2mm}
Unfortunately, our prediction on the re-encounter angle is bound to
the assumption of the circular path of the electron's motion.
Still, we think it useful to give a rough estimate of the size of the
expected shift of the interference peak by specifying typical values of the
relevant physical parameters.
To this end, we first point out that the arrival time $T$ of the electron beams is 
inversely proportional to the velocity $v$ of the electron beam.
The theoretically predicted re-encountering angle $\phi_f$ therefore depends 
on this velocity $v$ of the electron beam. 
It should be contrasted with the fact that the standard AB-effect is independent
of the electron velocity, and this fact is called the {\it dispersionless nature}
of the AB-effect \cite{Zeilinger1986, Peshkin1999, CBB2007}. 
In other words, the dispersionless nature is not the property 
of the time-dependent AB-effect at least as far as the shift of the interference 
peak is concerned. 
In the following trial estimate, we set $\Omega = 10^3 \,\mbox{rad / s}$, 
$\Phi_1 = 1.7 \times 10^{-9} \,\mbox{Wb}$,
$m = 9.1091 \times 10^{-13} \,\mbox{kg}$, $e = 1.6021 \times 10^{-19} \,\mbox{C}$,
and $\rho = 1 \,\mbox{m}$. The velocity $v$ of the electron is expressed in the
unit of $v_0 = 10^3 \,\mbox{m/s}$ and it is supposed to be gradually varied.
The left panel of Fig.\ref{Fig:fig3} shows the re-encountering angle $\phi_f$ 
in the unit of $\pi$ as a function of $v / v_0$, while the right panel shows the
same re-countering angle as a function of the inverse electron velocity ratio
$v_0 / v$. The oscillation of the re-encountering angle is clearly seen in
both figures. However, the advantage of the second plot is that we can see
the oscillation of $\phi_f / \pi$ more cleanly and independently of the choice
of the electron velocity range. This would enable us to choose the range of the
electron velocity such that it is convenient for the preparation of the experimental
setting. (For example, we can use beams for which the non-relativistic
treatment of the electron motion is justified.) 
From Fig.\ref{Fig:fig3}, we can estimate 
the size of the maximum shift of the re-encountering angle or the related shift of 
the peak position of interference pattern
as $\rho \,\phi_f \simeq 1 \,[\mbox{m}] \,\times \,\pi \,\times \,0.03 \simeq 9.4 \,
[\mbox{cm}]$, which we expect would be experimentally detectable. 

\section{Summaries and outlooks}
\label{section6}

A possible existence of the time-dependent AB effect was suggested many
years ago, but no experimental signal showing its existence has ever been
found. Even worse, there is no consensus on its existence or non-existence
based on firm theoretical grounds. 
Probably, the most eye-catching theoretical work on this difficult problem
is due to Singleton and collaborators \cite{SV2013},\cite{MS2014}.
Their argument is based on the 4-dimensional Stokes theorem, which dictates
that the time-dependent AB phase shift is given by either of the two
different expressions, i.e., as the space-time closed loop integral of the 4-vector
potential or as the 2-dimensional area integral of the electromagnetic
field strength tensor. 
Based on the area integral side of the electromagnetic field strength tensor, 
Singleton and Vagenas concluded that the effect 
of the induced electric field precisely cancels the time-dependent part of the 
AB phase shift. In this analysis, however, they did not pay enough attention to 
the question of whether they obtain the same prediction from both sides of 
the 4-dimensional Stokes theorem.
A little later, Macdougall and Singleton noticed that such a cancellation
does not occur, if the closed-loop integral side of the 4-dimensional
Stokes theorem is used, at least in the widely used $A^0 = 0$ gauge \cite{MS2014}.
Then, to take account of the effect of the induced electric field, they proposed 
to move from the $A^0 = 0$ gauge to a gauge generated by a gauge transformation
$A_\mu (x) \rightarrow A_\mu (x) + \partial_\mu \chi (x)$ with the multi-valued gauge 
function $\chi (x) = - \,K \, R^2 \,B (t) \,\phi / 2$ with $K$ 
being an arbitrary constant within the range $0 \leq K \leq 1$. 
They argue that the prediction of the AB phase shift based on the
closed-loop integral coincides with the prediction obtained from the area 
integral of the electromagnetic field only when the parameter $K$ is chosen to
be $1/2$. This observation further made them conclude that the expression of the 
closed loop integral of the 4-vector potential is not necessarily gauge invariant, 
and that the 4-dimensional Stokes theorem is likely to break down in the setting 
of the time-dependent AB effect.   

\vspace{2mm}
However, in the present paper, we have demonstrated 
that, if we treat the specificity of the multi-valued gauge transformation with great 
care, the closed-line integral of the vector potential is definitely a gauge-invariant 
quantity. Besides, the analysis in our previous paper \cite{WakaST2025} already 
showed that the 4-dimensional Stokes theorem as a mathematical theorem is likely 
to hold irrespective of the gauge choice even in the setting of the time-dependent 
AB effect. 
The analysis conducted there also showed that the cancellation argument 
by Singleton et al. is not justified.
The key factors of the argument are as follows :

\begin{itemize}
\item Careful treatment of the wedge product operation in the differential 
form framework, with which the 4-dimensional Stokes theorem is formulated.
\item Proper account of the fact that the coordinate variables $\rho, \phi$ 
and $t$ in the 4-dimensional Minkowski space are not independent variables.
\end{itemize}    

\vspace{1mm}
More recently, however, it has been recognized that, in the setting of the time-varying
magnetic flux, a closed space-time line integral of the vector potential alone does not
account for the entire contribution to the time-dependent AB phase shift.
There is an additional contribution to the net AB phase shift, which is called
the kinetic phase shift . It is given by the difference between the variations of 
the electron kinetic energies $\frac{1}{2} \,m \,\bm{v}^2$ along the right and 
left paths $C_1$ and $C_2$ surrounding the solenoid. Among others,
assuming semi-circle paths for both of $C_1$ and $C_2$, Gao analytically 
evaluated this kinetic phase shift \cite{Gao2025}. Surprisingly, it turns out that
by adding this kinetic phase shift term to the familiar AB phase shift part,
a very similar cancellation as claimed by Singleton et al. occurs, thereby
being led to the conclusion that the total AB phase shift reduces to
a time-independent constant. To understand the origin of this mysterious coincidence,        
we analyzed the kinetic phase shift with the utmost care and found that 
this term is transformed into a form that has a striking resemblance to the 
2-dimensional area integral of the induced electric field appearing in Singleton et al.'s 
analysis based on the 4-dimensional Stokes theorem.
However, as we have shown, the treatment by Singleton et al. is unjustified,
because there is a flaw in their treatment of the area integral of the electric field
within the 4-dimensional Stokes theorem.
After many twists and turns, we therefore arrive at the following conclusion.
Singleton et al.'s cancellation argument on the time-dependence of the net
AB phase shift may be justified not by the use of the 4-dimensional Stokes
theorem, but by the account of the effect of the induced electric field contained
in the kinetic phase shift term.   

\vspace{2mm}
Although the induced electric field seems to work so that the time dependence of the
net AB phase shift is cancelled, we found that it also produces another interesting phenomenon.
That is, the induced electric field generated by a sinusoidally oscillating 
magnetic flux inside the solenoid give rise an oscillation of the position of 
the interference peak of the electron beams. 
At the present stage, it is difficult to claim that the theoretical analysis
in the present paper gives a fully quantitative prediction on the time variation 
of the peak position of the interference pattern. 
The reason is that, at present, the analytically transparent 
treatment of the induced electric field is possible only for the circular path
of the electron. Strongly desirable is to find out what prediction we shall obtain
for more general or realistic choice of the path of the electron beams. 
Still, from the analysis carried out in sect.\ref{section5} by assuming a specific 
circular path, we can expect to observe very characteristic phenomena as follows.

\begin{itemize}
\item The interference pattern of the two electron beams observed on the screen
would be time-independent at least approximately and it is determined by the 
magnetic flux $\Phi (0)$ at the initial time.
\item The peak of the above interference pattern oscillates as a function of
the electron velocity $v$ or the inverse electron velocity $1 / v$
as shown in Fig.\ref{Fig:fig3}.  
\end{itemize}

Strictly speaking, the change of the electron motion due to the induced electric
field is just a dynamical effect, which can be understood even within the framework
of the classical mechanics. It deviates from the essence of the AB effect, which 
is an interference phenomenon between the electron beams under the influence 
of the vector potential. 
Nonetheless, the simultaneous confirmation of the above two closely linked 
phenomena are expected to help us get a glimpse of the time-dependent AB e
effect, the real identity of which has remained unclarified for a long time.


\section*{Acknowledgement}
The author of the paper would like to thank the members of the KEK
theory center, especially for helpfull discussion about the function of
the 4-dimensional Stokes theorem.
\




\bibliographystyle{unsrt}
\bibliography{References}

\end{document}